\documentclass{article}
\usepackage{microtype}
 \usepackage{enumitem}
\usepackage{amsmath,amssymb,graphicx,booktabs,tabularx,array}
\usepackage{amsthm}
\usepackage{xspace}
\usepackage{listings,tikz}
\usetikzlibrary{arrows.meta,positioning}
\usepackage{hyperref}
\usepackage[preprint]{icml2027}
\icmltitlerunning{Cov-EPLB: Covariance-Aware Expert Parallel Load Balancing}
\theoremstyle{definition}

\usepackage{tcolorbox}
\usepackage{subcaption}
\tcolorboxenvironment{observation}{
  colback=blue!4, colframe=blue!55!black,
  boxrule=0pt, leftrule=2pt, arc=0pt,
  left=5pt, right=5pt, top=3pt, bottom=3pt,
  before skip=8pt, after skip=8pt
}
\newcommand{\method}{{Cov-EPLB}\xspace}
\newtheorem{example}{Example}
\tcbuselibrary{breakable}
\tcolorboxenvironment{example}{
  breakable,
  colback=gray!5, colframe=gray!55!black,
  boxrule=0pt, leftrule=2pt, arc=0pt,
  left=5pt, right=5pt, top=3pt, bottom=3pt,
  before skip=6pt, after skip=6pt
}
\newtheorem{proposition}{Proposition}

\begin{document}
\twocolumn[
\icmltitle{Cov-EPLB: Covariance-Aware Expert Parallel Load Balancing}
\begin{icmlauthorlist}
  \icmlauthor{Ziqi Yin}{NTU}
  \icmlauthor{Bowen Wang}{Inferact}
  \icmlauthor{Jiachen Shi}{NTU}
  \icmlauthor{Bin Cui}{PKU}
\end{icmlauthorlist}
\icmlaffiliation{NTU}{Nanyang Technological University}
\icmlaffiliation{Inferact}{Inferact, Inc.}
\icmlaffiliation{PKU}{Peking University}
\icmlcorrespondingauthor{Ziqi Yin}{ziqi003@e.ntu.edu.sg}
\vskip 0.3in
]
\printAffiliationsAndNotice{}

\begin{abstract}
Although expert parallelism (EP) scales sparse Mixture-of-Experts (MoE) LLMs across GPUs, it remains bottlenecked by instantaneous straggler GPUs. Existing methods balance only the long-term average per-GPU load, mitigating first-order mean skew while overlooking second-order fluctuations. In this study, we first decompose cross-GPU load variance on real serving traces, observing that a large portion of the total imbalance stems from second-order step-to-step fluctuation, i.e., co-activated experts on the same GPU fire together to create a straggler in one step, yet stay idle in another. To fill this gap, we propose the Covariance-Aware Expert Parallel Load Balancing strategy (\method), which directly minimizes total cross-GPU variance through three composable components. First, during model loading, \method predicts expert correlations from checkpoint router weights via the shared cross-layer routing subspace and spreads co-activated experts across GPUs. Second, \method performs online expert swapping without extra memory, tracking co-activation cost and exchanging expert pairs across GPUs when the variance reduction exceeds a statistical noise threshold. Third, when redundant slots are available, \method mitigates single-expert surges via tile-aware in-step dynamic routing and co-activation-aware redundant placement. On 8 NVIDIA B200 GPUs, \method achieves near-oracle performance. This paper presents the full technical report accompanying the \href{https://vllm.ai/blog/2026-12-12-cov-eplb-expert-load-balancing}{vLLM blog post}.
\end{abstract}

\section{Introduction}
\label{sec:intro}
Sparse Mixture-of-Experts (MoE) Transformers~\citep{qwen4max26,tencent_hy4_2026,mistral2026mistrallarge4,inkling2mini26,deepseekai2026deepseekv41flash,amazon2026ergo} have become the dominant architectural paradigm for frontier large language models (LLMs), which route each token to only $k \ll E$ specialized feed-forward experts per layer. At deployment scale, existing LLMs containing hundreds of experts are distributed across GPUs via expert parallelism (EP)~\citep{lepikhin2021gshard}, where each GPU hosts a disjoint subset of experts. Because every MoE layer exchanges activations across GPUs through synchronous Dispatch and Combine barriers, the wall-clock latency of each step is governed by the maximum load on the straggler GPU.

\begin{figure}[t]
  \centering
  \includegraphics[width=\columnwidth]{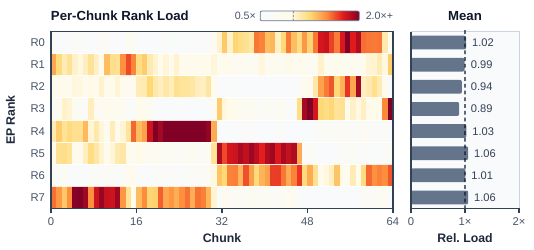}
  \caption{\textbf{Windowed averages hide severe per-chunk stragglers under EP8.} Left: per-chunk relative GPU load $L_r(t)$ on Inkling-2 Layer~22 across 64 consecutive multi-domain chunks. Right: the corresponding windowed mean $\bar{L}_r$. Hotspots shift sharply across GPUs: \texttt{R7}\,$\to$\,\texttt{R4}\,$\to$\,\texttt{R5}\,$\to$\,\texttt{R0}, with \texttt{R0} and \texttt{R7} swinging between $0.35\times$ and $2.06\times$. Although every GPU's windowed mean stays nearly uniform between $0.89\times$ and $1.06\times$, per-chunk stragglers reach $1.79\times$ on average and $2.21\times$ at peak, with $98.4\%$ of total load variance driven by second-order fluctuation.}
  \label{fig:motivation}
\end{figure}

To mitigate such skew, existing training and inference  systems~\citep{shoeybi2019megatron, kwon2023vllm,zheng2024sglang} adopt an expert parallelism load balancer (EPLB)~\citep{deepseekeplb} that tracks per-expert token counts and periodically relocates or replicates hot experts. However, these balancers capture only windowed mean loads while overlooking second-order variance across chunks. For example, GPU~0 and GPU~7 may alternate between overloaded and underloaded across chunks: the long-term average looks uniform, yet every chunk still suffers from a severe straggler. We illustrate this phenomenon on Inkling-2 in Figure~\ref{fig:motivation}: Layer~22 exhibits nearly uniform windowed means from $0.89\times$ to $1.06\times$, yet incurs a $1.79\times$ average and $2.21\times$ peak per-chunk straggler. EPLB remains blind to such second-order step-to-step fluctuation.

To address this limitation, we introduce the Covariance-Aware Expert Parallel Load Balancing strategy (\method). First, \method predicts which experts tend to co-activate solely from checkpoint router weights. Because the Transformer hidden space carries many non-routing features~\citep{elhage2021mathematical,chi2022representation}, raw single-layer router similarity is noisy. To filter out this noise, \method pools normalized router projections across all layers to reinforce the shared routing subspace and suppress unrelated features, yielding clean per-layer correlations. Guided by these correlations, \method disperses strongly correlated experts across GPUs by consistently permuting router and FFN weights during model loading in negligible time.

Second, \method performs online expert swapping without extra memory to adapt to live traffic shifts that form new co-activated expert clusters. In particular, \method maintains a window of per-step costs for each expert and asynchronously constructs an $E \times E$ co-activation Gram matrix on the CPU, where $E$ is the number of experts and its intra-GPU sum directly equals the total cross-GPU load variance over that window, thereby jointly capturing both first-order mean skew and second-order step-to-step fluctuation. Starting from the current layout, \method greedily exchanges expert pairs across GPUs to minimize this objective and halts once the gain fall below a statistical noise floor.

Third, while swapping minimizes the off-diagonal terms of this Gram matrix, permuting experts without redundancy cannot reduce its diagonal entries when a single hot expert alone exceeds a GPU's ideal token share. When redundant slots per GPU are available, \method introduces a in-step dynamic routing algorithm that exchanges compact per-expert counts over NVLink before dispatch and greedily splits each replicated expert's cost between its two host GPUs, overlapping with dispatch preparation to leave the MoE kernel undelayed. Guided by this solver, \method selects redundant replicas by simulating in-step splitting over the recorded load window, naturally avoiding target GPUs that co-activate with hot experts.

Our main contributions are summarized as follows:
\begin{enumerate}[leftmargin=*, itemsep=0pt, topsep=0pt, parsep=0pt]
    \item \textbf{Variance decomposition.} We orthogonally decompose cross-GPU load variance and show on real MoE traces that second-order co-activation fluctuation drives a large share of imbalance.
    \item \textbf{The \method framework.} We propose three composable components to minimize total cross-GPU variance: load-time expert dispersion with zero runtime overhead, online covariance-aware swapping via an $E \times E$ co-activation Gram matrix without extra memory, and in-step dynamic routing with replay-guided redundant placement when spare slots are available.
    \item \textbf{Empirical evaluation.} Implemented in vLLM on eight NVIDIA B200 GPUs, \method achieves near-oracle prefill and decode throughput across Inkling-2 and DeepSeek-V4.1-Flash.
\end{enumerate}

\section{Background and Motivation}
\label{sec:bg}
\subsection{Preliminaries}
\label{sec:bg-ep}
Mixture-of-Experts (MoE) was introduced to deep learning by~\citet{shazeer2017outrageously} and scaled through Transformers~\citep{lepikhin2021gshard,fedus2022switch} to frontier LLMs~\citep{deepseek2024v3,yang2025qwen3}. In a Transformer MoE layer $l \in \{0, \dots, L-1\}$ with hidden dimension $H$ and $E$ routed experts, a learned linear router $W_l \in \mathbb{R}^{E \times H}$ computes gating logits $W_l x$ for each token $x \in \mathbb{R}^H$ and activates only the top-$k$ experts ($k \ll E$).

As MoE LLMs scale up, fitting all parameters on a single GPU becomes infeasible. Expert Parallelism (EP) addresses this by partitioning $E$ experts across $R$ GPUs. By default, existing training and serving systems such as vLLM, SGLang, and Megatron-LM~\citep{shoeybi2019megatron,kwon2023vllm,zheng2024sglang} use linear placement, assigning a contiguous block of $E/R$ experts to each GPU. In practice, EP is commonly combined with Data Parallelism (DP) or Tensor Parallelism (TP). Under DP+EP, each GPU processes a distinct token batch, exchanges activations across GPUs via synchronous Dispatch and Combine collectives as in MegaMoE~\citep{deepgemm2025}, and executes local Grouped-GEMM. Under TP+EP, all GPUs hold replicated token representations, compute their local experts via Grouped-GEMM, and combine outputs via All-Reduce. In both settings, all $R$ GPUs must synchronize before completing each MoE layer, leaving the layer latency governed by the slowest straggler GPU.

To mitigate straggler GPUs, representative EP load balancers such as EPLB~\citep{deepseekeplb} track windowed per-expert token counts and asynchronously reorder experts across GPUs to equalize average per-GPU loads. Beyond this, EPLB can also allocate $K > 0$ redundant physical slots per GPU ($E + RK$ slots in total) to replicate hot experts across multiple GPUs and split their tokens. Table~\ref{tab:notation} summarizes the key notation used throughout the paper.

\begin{table}[t]
\centering
\caption{Key notation used in \method.}
\label{tab:notation}
\vspace*{-0.5em}
\footnotesize
\setlength{\tabcolsep}{5pt}
\renewcommand{\arraystretch}{1.15}
\begin{tabularx}{0.95\columnwidth}{@{}lX@{}}
\toprule
\textbf{Symbol} & \textbf{Description} \\
\midrule
$L,\, H$ & Number of MoE layers and hidden dimension \\
$E,\, R,\, K$ & Experts, GPUs, and redundant slots per GPU \\
$\pi,\, \mathcal{E}_r$ & Expert placement and expert set on GPU $r$ \\
$\ell_i(t),\, L_r(t)$ & Relative load of expert $i$ and GPU $r$ \\
\addlinespace[3pt]
$W_l,\, \tilde{W}_l$ & Raw and centered router weights of layer $l$ \\
$P,\, \rho_{ij}$ & Cross-layer probes and correlation proxy \\
\addlinespace[3pt]
$N,\, B_M$ & Active window steps and M-tile size \\
$w_t,\, G$ & Step weight and co-activation Gram matrix \\
$V(\pi)$ & Weighted cross-GPU load variance \\
\bottomrule
\end{tabularx}
\vspace*{-1em}
\end{table}

\subsection{Variance Decomposition}
\label{sec:bg-var}
To diagnose why stragglers persist, consider an MoE layer over $N$ active steps $t \in \{1, \dots, N\}$ with any normalized step weights $\{w_t\}_{t=1}^{N}$ ($\sum_{t=1}^{N} w_t = 1$) under placement $\pi$, where GPU $r$ hosts experts $\mathcal{E}_r$. At each step $t$, let $\ell_i(t) \ge 0$ be expert $i$'s load normalized by the per-GPU average, so GPU $r$'s relative load $L_r(t) = \sum_{i \in \mathcal{E}_r} \ell_i(t)$ has cross-GPU mean $\frac{1}{R}\sum_{r=0}^{R-1} L_r(t) = 1$.

\begin{proposition}[Variance Decomposition]
\label{prop:variance}
Under any placement $\pi$ and normalized step weights $\{w_t\}_{t=1}^{N}$, let $\mathbb{E}_t[\cdot] = \sum_{t=1}^{N} w_t(\cdot)$ and $\bar{L}_r = \mathbb{E}_t[L_r(t)]$. The expected cross-GPU load variance decomposes orthogonally into first-order mean skew and second-order per-step fluctuation:
\begin{equation}
\label{eq:var-decomp}
\underbrace{\mathbb{E}_t[\mathrm{Var}_r(L_r(t))]}_{\text{Total}}
= \underbrace{\mathrm{Var}_r(\bar{L}_r)}_{\text{Mean skew}}
+ \underbrace{\frac{1}{R}\sum_{r=0}^{R-1}\sum_{i,j \in \mathcal{E}_r}\mathrm{Cov}_t(\ell_i, \ell_j)}_{\text{Step fluctuation}}.
\end{equation}
\end{proposition}

\begin{proof}
Since $L_r(t)$ has cross-GPU mean $1$ at every step $t$ and $\bar{L}_r = \mathbb{E}_t[L_r(t)]$, expanding the variance and interchanging $\mathbb{E}_t$ with the average over $r$ gives
\begin{align*}
    &\mathbb{E}_t[\mathrm{Var}_r(L_r(t))] \\
    &= \mathbb{E}_t\!\left[\frac{1}{R}\sum_{r=0}^{R-1} \big(L_r(t) - 1\big)^2\right] \\
    &= \frac{1}{R}\sum_{r=0}^{R-1} \mathbb{E}_t\!\left[\big((\bar{L}_r - 1) + (L_r(t) - \bar{L}_r)\big)^2\right] \\
    &= \frac{1}{R}\sum_{r=0}^{R-1} (\bar{L}_r - 1)^2
     + \frac{2}{R}\sum_{r=0}^{R-1} (\bar{L}_r - 1)\underbrace{\mathbb{E}_t[L_r(t) - \bar{L}_r]}_{=\,0} \\
    &\quad {}+ \frac{1}{R}\sum_{r=0}^{R-1} \mathbb{E}_t\!\left[\big(L_r(t) - \bar{L}_r\big)^2\right] \\
    &= \mathrm{Var}_r(\bar{L}_r) + \frac{1}{R}\sum_{r=0}^{R-1}\mathrm{Var}_t(L_r(t)) \\
    &= \mathrm{Var}_r(\bar{L}_r) + \frac{1}{R}\sum_{r=0}^{R-1}\sum_{i,j \in \mathcal{E}_r}\mathrm{Cov}_t(\ell_i, \ell_j).
\end{align*}
The cross term vanishes by $\bar{L}_r = \mathbb{E}_t[L_r(t)]$, the second-to-last equality uses that $\bar{L}_r$ has cross-GPU mean $1$ together with the definition of $\mathrm{Var}_t$, and the last equality substitutes $L_r(t) = \sum_{i \in \mathcal{E}_r} \ell_i(t)$.
\end{proof}

EPLB targets only the first-order mean-skew term $\mathrm{Var}_r(\bar{L}_r)$, leaving second-order step-to-step fluctuation unaddressed. On our serving traces C1--C3 (detailed in \S\ref{sec:exp-setup}), mean skew accounts for roughly $70\%$ of total variance on stationary single-domain inputs (C1), whereas second-order fluctuation exceeds $70\%$ under domain-shift workloads (C2--C3). Therefore, we propose \method to directly minimize total cross-GPU load variance.

\section{Cov-EPLB}
\label{sec:method}
\method minimizes cross-GPU load variance through three composable components: (1)~load-time expert dispersion (\S\ref{sec:method-init}) to separate correlated experts using checkpoint router weights, (2)~online covariance-aware swapping (\S\ref{sec:method-online}) to jointly reduce mean skew and co-activation variance during serving ($K{=}0$), and (3)~in-step dynamic routing (\S\ref{sec:method-split}) with redundant placement to split hot-expert tokens across GPUs when $K{>}0$ redundant slots per GPU are available. We detail each component in turn below.

\subsection{Load-Time Expert Dispersion}
\label{sec:method-init}
At model load time, first-order mean skew depends on unseen traffic. We therefore target the second-order term in Equation~\eqref{eq:var-decomp}, where $\mathrm{Cov}_t(\ell_i, \ell_j) = \sigma_i \sigma_j\,\mathrm{corr}_t(\ell_i, \ell_j)$. Assuming equal unknown expert variances $\sigma_i^2$, layer $l$'s objective reduces to:
\begin{equation}
\label{eq:ideal-obj}
\min_{\pi:\,|\mathcal{E}_r|=E/R}
\sum_{r=0}^{R-1}\sum_{i,j \in \mathcal{E}_r} \mathrm{corr}_t(\ell_i, \ell_j).
\end{equation}
On real hidden states $X$, these correlations stem from top-$k$ selection over routing logits $W_l X^\top$. Centering $W_l$ across experts as $\tilde{W}_l = W_l - \tfrac{1}{E}\mathbf{1}\mathbf{1}^\top W_l$ removes shared logit offsets, so logit similarity is governed by $\tilde{W}_l (X^\top X) \tilde{W}_l^\top$.

\begin{figure}[t]
\centering
\includegraphics[width=0.9\linewidth]{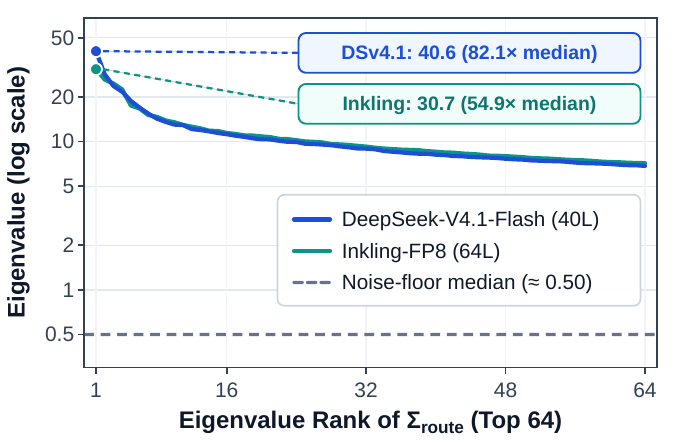}
\caption{\textbf{Low-rank shared routing subspace across MoE layers.} Top-64 eigenvalues of the layer-averaged router covariance $\Sigma_{\text{route}}$ computed purely from checkpoint router weights. Leading eigenvalues reach $54.9\times$ (Inkling-2) and $82.1\times$ (DeepSeek-V4.1-Flash) above the noise-floor median.}
\label{fig:spectrum}
\end{figure}

A natural baseline computes single-layer router dot products $\tilde{W}_l \tilde{W}_l^\top$, implicitly replacing $X^\top X$ with $I_H$ and weighting all $H$ dimensions equally. However, most hidden dimensions carry non-routing features~\citep{elhage2021mathematical,chi2022representation}, so $I_H$ dilutes true co-activation with noise. Because all MoE layers read from the same residual stream, routing directions recur  across all layers while layer-local noise averages out. The layer-averaged router covariance
\begin{equation}
\label{eq:sigma-route}
\Sigma_{\text{route}}
= \frac{H}{L}\sum_{l=0}^{L-1}
  \frac{\tilde{W}_l^\top \tilde{W}_l}{\|\tilde{W}_l\|_F^2},
\end{equation}
normalizes each layer to unit mean eigenvalue and confirms a sharply low-rank shared subspace in Figure~\ref{fig:spectrum}, with leading eigenvalues $54.9\times$ on Inkling-2 and $82.1\times$ on DeepSeek-V4.1-Flash above the noise-floor median.

This shared subspace directly substitutes for $X$. We unit-normalize each row of $\tilde{W}_l$ as $p_{l,i} = \tilde{w}_{l,i}/\|\tilde{w}_{l,i}\|_2$ to match RMSNorm scale and prevent high-norm rows from dominating, then stack all $LE$ rows across layers into \textbf{synthetic probes} $P \in \mathbb{R}^{(LE) \times H}$. Feeding $P$ into $\tilde{W}_l$ yields $\tilde{W}_l (P^\top P) \tilde{W}_l^\top$, replacing $I_H$ with the row-normalized counterpart of $\Sigma_{\text{route}}$.

However, raw signed scores $\tilde{W}_l P^\top$ are biased because negative scores from jointly inactive experts produce positive products when $k \ll E$, whereas hard top-$k$ is overly sparse. We therefore apply $\mathrm{ReLU}$, center each row across the $LE$ probes, and normalize to obtain correlation proxy $\rho_{ij}$:
\begin{equation}
\label{eq:relu-probes}
\begin{aligned}
Z_l &= \max(0, \tilde{W}_l P^\top),
&
\tilde{Z}_l &= Z_l - \frac{1}{LE} Z_l \mathbf{1}\mathbf{1}^\top, \\
\hat{z}_i &= \frac{\tilde{z}_i}{\|\tilde{z}_i\|_2},
&
\rho_{ij} &= \hat{z}_i^\top \hat{z}_j,
\end{aligned}
\end{equation}
where $\tilde{z}_i^\top$ is row $i$ of $\tilde{Z}_l$. Substituting $\rho_{ij} = \hat{z}_i^\top \hat{z}_j$ into Equation~\eqref{eq:ideal-obj} yields
\begin{equation}
\label{eq:vec-cancel}
\sum_{r=0}^{R-1}\sum_{i,j \in \mathcal{E}_r} \rho_{ij}
= \sum_{r=0}^{R-1}\left\|\sum_{i \in \mathcal{E}_r} \hat{z}_i\right\|_2^2,
\end{equation}
which disperses positively correlated experts across GPUs and pairs anti-correlated ones together. At load time, the $R$ GPUs solve disjoint layers in parallel, then consistently renumber router rows, biases, and routed FFN weights while keeping shared experts fixed.

\subsection{Online Covariance-Aware Dynamic Swapping}
\label{sec:method-online}
Whereas load-time expert dispersion targets only static, weight-predicted second-order correlations, live serving traffic shifts across domains and request lengths, introducing both skewed per-expert average loads and new co-activated expert groups. Online covariance-aware swapping dynamically rebalances experts at $K{=}0$ during serving to minimize both first-order mean skew and second-order fluctuations jointly without stalling GPU execution. To capture hardware cost across prefill and decode, we map each expert's token count $c_i(t)$ at step $t$ to its Grouped-GEMM tile cost using the kernel's exposed M-tile alignment $B_M$ (e.g., $128$ for DeepGEMM, $16$ for MegaMoE):
\begin{equation}
\label{eq:tile-cost}
\phi(c) =
\begin{cases}
1 + \lceil c / B_M \rceil, & c > 0, \\
0, & c = 0.
\end{cases}
\end{equation}
Here, the constant $1$ captures the fixed HBM weight read paid by every active expert, while $\lceil c / B_M \rceil$ counts the executed M-tiles.
\begin{example}[Tile-Aware Cost vs.\ Token Count]
\label{ex:tile-cost}
Activating two single-token experts incurs a tile cost of $(1+1) + (1+1) = 4$ (two HBM weight reads and two M-tiles), whereas processing two M-tiles (up to $2B_M$ tokens) on a single expert costs only $1 + 2 = 3$. Raw token counts invert this ordering, whereas Equation~\eqref{eq:tile-cost} reflects the true Grouped-GEMM cost.
\end{example}

For a single MoE layer, consider a window of $N$ active steps $t \in \{1, \dots, N\}$. At step $t$, let $\phi_t \in \mathbb{R}^E$ collect the per-expert tile costs $\phi(c_i(t))$ with total layer cost $T_t = \sum_{i=0}^{E-1}\phi(c_i(t)) > 0$. Normalizing GPU $r$'s cost by the ideal per-GPU share $T_t / R$ gives its relative load
\begin{equation}
\label{eq:rel-load}
L_r(t)
= \frac{\sum_{i \in \mathcal{E}_r}\phi(c_i(t))}{T_t / R}
= \sum_{i \in \mathcal{E}_r}\ell_i(t),
\end{equation}
where $\ell_i(t) = R\,\phi(c_i(t))/T_t$. By construction, $L_r(t)$ has cross-GPU mean $1$ at every step, matching \S\ref{sec:bg-var}.

To prioritize heavy steps over light tail steps, we weight each step by its share of window work, $w_t = T_t / \sum_{s=1}^{N} T_s$, and minimize the work-weighted cross-GPU load variance:
\begin{equation}
\label{eq:online-obj}
V(\pi) = \sum_{t=1}^{N} w_t\,\mathrm{Var}_r(L_r(t)).
\end{equation}
By Proposition~\ref{prop:variance} under step weights $w_t$, minimizing Equation~\eqref{eq:online-obj} jointly suppresses first-order mean skew and second-order step fluctuation.

To evaluate candidate swaps without replaying all $N$ steps, we substitute $\mathrm{Var}_r(L_r(t)) = \frac{1}{R}\sum_{r=0}^{R-1} L_r(t)^2 - 1$ and swap the sums over $t$ and $r$:
\begin{equation}
\label{eq:var-gram}
\begin{aligned}
V(\pi)
&= \frac{1}{R}\sum_{r=0}^{R-1}\sum_{i,j \in \mathcal{E}_r} G_{ij} - 1 \\
&= \frac{1}{R}\sum_{r=0}^{R-1}\left\|\sum_{i \in \mathcal{E}_r} u_i\right\|_2^2 - 1,
\end{aligned}
\end{equation}
where $u_i(t) = \sqrt{w_t}\,\ell_i(t)$ is expert $i$'s weighted load trajectory and $G_{ij} = u_i^\top u_j = \sum_{t=1}^{N} w_t\,\ell_i(t)\ell_j(t)$ forms the $E \times E$ co-activation Gram matrix:
\begin{equation}
\label{eq:gram}
\begin{aligned}
G
&= \frac{R^2}{\sum_{s=1}^{N} T_s}\sum_{t=1}^{N}\frac{\phi_t\,\phi_t^\top}{T_t} \\
&= \frac{R^2}{\sum_{s=1}^{N} T_s}\,\tilde{\Phi}^\top \tilde{\Phi},
\end{aligned}
\end{equation}
with $\tilde{\Phi} \in \mathbb{R}^{N \times E}$ stacking the scaled step-cost rows $\phi_t^\top / \sqrt{T_t}$. Thus, Equation~\eqref{eq:var-gram} shares the exact vector-norm geometry of load-time dispersion in Equation~\eqref{eq:vec-cancel}, except $u_i$ retains each expert's mean load and fluctuation scale. In practice, we build $G$ across layers by scaling each active step row by $T_t^{-1/2}$, running a single batched matrix multiplication $\tilde{\Phi}^\top \tilde{\Phi}$, scaling by $R^2 / \sum_s T_s$, and symmetrizing. This summarizes the window in $O(E^2)$ memory per layer so any pairwise swap is scored in $O(1)$ time.

\begin{example}[Co-Activation Gram Matrix $G$]
\label{ex:gram}
Consider $R{=}2$ GPUs, $E{=}4$ experts, and $N{=}2$ steps. In step~1, experts~0 and~1 co-activate with tile cost $2$ each, giving $\phi_1{=}[2,2,0,0]^\top$ and layer total $T_1{=}4$. In step~2, experts~2 and~3 co-activate, giving $\phi_2{=}[0,0,2,2]^\top$ and $T_2{=}4$. Under default linear placement $\mathcal{E}_0{=}\{0,1\}$ and $\mathcal{E}_1{=}\{2,3\}$, step~1 yields relative loads $L_0(1){=}2$ and $L_1(1){=}0$, while step~2 flips them to $L_0(2){=}0$ and $L_1(2){=}2$. Both GPUs therefore have identical mean load $\bar{L}_0{=}\bar{L}_1{=}1$, so first-order EPLB sees zero mean skew and makes no move, even though one GPU is $2\times$ overloaded while the other is idle on every step, giving $V{=}1$.

To build $G$ via Equation~\eqref{eq:gram}, dividing each step row $\phi_t^\top$ by $\sqrt{T_t}{=}2$ yields scaled rows $\tilde{\phi}_1^\top{=}[1,1,0,0]$ and $\tilde{\phi}_2^\top{=}[0,0,1,1]$ of $\tilde{\Phi}$, where rows index steps and columns index experts. Multiplying $\tilde{\Phi}^\top\tilde{\Phi}$ by $R^2/(T_1{+}T_2) = 4/8 = 0.5$ gives
{\setlength{\abovedisplayskip}{4pt}\setlength{\belowdisplayskip}{4pt}%
\[\small
G = 0.5\,\tilde{\Phi}^\top\tilde{\Phi} =
\setlength{\arraycolsep}{3pt}\renewcommand{\arraystretch}{0.82}
\begin{bmatrix}
0.5 & 0.5 & 0 & 0 \\
0.5 & 0.5 & 0 & 0 \\
0 & 0 & 0.5 & 0.5 \\
0 & 0 & 0.5 & 0.5
\end{bmatrix},
\]}%
where diagonal entries $G_{ii}{=}0.5$ capture each expert's own load, $G_{01}{=}G_{23}{=}0.5$ flag co-activated pairs, and $G_{02}{=}G_{13}{=}0$ indicate experts that never fire together. By Equation~\eqref{eq:var-gram}, under $\mathcal{E}_0{=}\{0,1\}$ and $\mathcal{E}_1{=}\{2,3\}$, each GPU's intra-GPU sum is $G_{00}{+}G_{01}{+}G_{10}{+}G_{11}{=}2$, giving $V{=}0.5(2{+}2){-}1{=}1$. Swapping experts $1 \leftrightarrow 2$ to $\mathcal{E}_0{=}\{0,2\}$ and $\mathcal{E}_1{=}\{1,3\}$ lowers each GPU's sum to $G_{00}{+}G_{02}{+}G_{20}{+}G_{22}{=}1$, reducing $V$ to $0.5(1{+}1){-}1{=}0$ with exact $1\times$ load on both GPUs at every step.
\end{example}

At each rebalance boundary, the main GPU stream snapshots the recorded load window in roughly $10\,\mu\text{s}$ and immediately resumes inference. A background worker copies the snapshot asynchronously into pre-allocated pinned host memory, shards layers across the $R$ CPU workers via Gloo to aggregate logical expert counts, constructs $G$, and solves placements off the GPU and NCCL critical path. For overlapping windows where the rebalance interval is shorter than the window size, live load history is remapped in place upon commit so recorded counts follow moved experts across transfers. Non-overlapping windows are cleared after the final commit to avoid mixing old and new layouts.

Starting from the current layout, each layer greedily applies up to $\lfloor E/2 \rfloor$ steepest variance-reducing pairwise swaps across GPUs to minimize Equation~\eqref{eq:var-gram}, breaking ties deterministically. Let $\Delta V_{\text{swap}} = V(\pi_{\text{old}}) - V(\pi_{\text{new}})$ denote the variance reduction of a candidate swap. To skip already balanced layers without tuning constants, a swap is accepted only when it clears a noise floor:
\begin{equation}
\label{eq:stop-gates}
\Delta V_{\text{swap}} > \frac{2}{E\sqrt{N}},
\end{equation}
where $N \ge 1$ is the number of active steps. Because empirical variance over $N$ steps carries $O(1/\sqrt{N})$ sampling noise and each swap moves $2$ of the $E$ experts, $\tfrac{2}{E\sqrt{N}}$ requires every accepted swap to beat its $2/E$ share of the noise floor. Swapping stops once no pair clears Equation~\eqref{eq:stop-gates}. Layers with no accepted swaps skip migration entirely, and when swaps occur, stationary experts stay in their original physical slots to minimize weight copies.

\subsection{In-Step Dynamic Routing}
\label{sec:method-split}
Separating Equation~\eqref{eq:var-gram} into off-diagonal pairs $i \neq j$ and diagonal entries $i = j$ exposes a fundamental limitation of zero-redundancy balancing:
\begin{equation}
\label{eq:gram-diag}
V(\pi)
= \underbrace{\frac{1}{R}\sum_{r=0}^{R-1}\sum_{\substack{i,j \in \mathcal{E}_r \\ i \neq j}} G_{ij}}_{\text{off-diag., } K=0}
+ \underbrace{\frac{1}{R}\sum_{i=0}^{E-1} G_{ii}}_{\text{diag.\ invariant}}
- 1,
\end{equation}
where $G_{ii} = \mathbb{E}_t[\ell_i(t)^2] = \bar{\ell}_i^2 + \mathrm{Var}_t(\ell_i)$ captures a single expert's mean and burst load. Through the off-diagonal terms $G_{ij}$, the swapping in \S\ref{sec:method-online} already separates co-activated experts and places hot experts onto colder GPUs. However, the diagonal sum $\frac{1}{R}\sum_{i=0}^{E-1} G_{ii}$ is invariant under all $K{=}0$ permutations. When a single expert alone exceeds a GPU's ideal token share, reordering merely moves the straggler. Reducing $G_{ii}$ requires replicating hot experts across GPUs with $K{>}0$ spare slots per GPU and splitting their tokens in-step.

However, making $K{>}0$ replication effective in practice is non-trivial. Existing balancers such as EPLB~\citep{deepseekeplb} face two key pitfalls. First, because they place redundant replicas using only first-order windowed means, a hot expert's replica is often assigned to a GPU whose existing experts co-activate with it, leaving the target GPU busy on the exact steps when relief is needed. Second, balancing purely by raw token counts ignores Grouped-GEMM M-tile alignment and can split an expert across a tile boundary, introducing an extra partially filled tile and an extra HBM weight read across the two GPUs and slowing down overall execution.

To address these pitfalls, \method first introduces a tile-aware in-step dynamic routing algorithm and then builds a redundant placement policy upon it. Suppose each GPU already hosts $E/R$ primary slots alongside $K$ spare slots, placing each replicated expert on two distinct GPUs. Right after top-$k$ gating and before token dispatch, each GPU exchanges its local per-expert token counts over NVLink to obtain identical global totals. Starting from per-GPU M-tile loads, each GPU runs an iterative greedy solver that divides each replicated expert's integer M-tile demand between its two host GPUs to equalize their total tile loads. Because all GPUs hold identical totals, each independently obtains the same split and divides its local tokens accordingly without extra communication. Splitting is applied only when it strictly lowers the peak per-GPU tile load. Finally, this routine overlaps with dispatch preparation, such as communication-buffer staging, leaving the underlying MoE kernel undelayed.

Guided by this routing algorithm, \method's redundant placement policy directly resolves the co-activation pitfall. At each rebalance, \method first updates the $E$ primary slots using the covariance objective of \S\ref{sec:method-online} to disperse co-activated experts. It then screens the $\min(E, (K{+}1)R)$ experts with the highest total tile demand and greedily selects up to $RK$ replicas, choosing in each round the expert and target GPU that most reduce the summed per-step peak tile load across the window when simulating the tile solver. If a candidate GPUs hosts experts that co-activate with a hot expert, it is already busy during the expert's surges, so simulated splitting yields little peak reduction, and \method will not pick it.

\section{Experiments}
\label{sec:exp}

\begin{table*}[t]
\centering
\caption{\textbf{End-to-end disaggregated prefill latency across C1--C3.} Values report wall-clock latency in seconds (lower is better), with throughput speedup over Static EP in parentheses.}
\label{tab:e2e-prefill}
\vspace{4pt}
\small
\renewcommand{\arraystretch}{1.15}
\begin{tabular*}{0.94\textwidth}{@{\extracolsep{\fill}}lrrrr@{}}
\toprule
\textbf{Method} & \textbf{C1 (s)} & \textbf{C2 (s)} & \textbf{C3 (s)} & \textbf{Mean (s)} \\
\midrule
\multicolumn{5}{@{}l}{\textbf{Inkling-2} ($\text{TP8}, \text{EP8}, W{=}256, S{=}64$)} \\
\addlinespace[2pt]
\hspace{0.8em}Static EP & 39.186 {\footnotesize (1.000$\times$)} & 40.591 {\footnotesize (1.000$\times$)} & 39.260 {\footnotesize (1.000$\times$)} & 39.679 {\footnotesize (1.000$\times$)} \\
\hspace{0.8em}Load-Time Dispersion & 38.073 {\footnotesize (1.029$\times$)} & 39.650 {\footnotesize (1.024$\times$)} & 38.512 {\footnotesize (1.019$\times$)} & 38.745 {\footnotesize (1.024$\times$)} \\
\hspace{0.8em}Load-Time Dispersion + EPLB & 36.988 {\footnotesize (1.059$\times$)} & 39.711 {\footnotesize (1.022$\times$)} & 38.399 {\footnotesize (1.022$\times$)} & 38.366 {\footnotesize (1.034$\times$)} \\
\hspace{0.8em}\textbf{\method ($K{=}0$)} & \textbf{36.608} {\footnotesize \textbf{(1.070$\times$)}} & \textbf{38.642} {\footnotesize \textbf{(1.050$\times$)}} & \textbf{37.529} {\footnotesize \textbf{(1.046$\times$)}} & \textbf{37.593} {\footnotesize \textbf{(1.055$\times$)}} \\
\hspace{0.8em}\textbf{\method (Full, $K{=}2$)} & \textbf{35.860} {\footnotesize \textbf{(1.093$\times$)}} & \textbf{38.007} {\footnotesize \textbf{(1.068$\times$)}} & \textbf{36.774} {\footnotesize \textbf{(1.068$\times$)}} & \textbf{36.880} {\footnotesize \textbf{(1.076$\times$)}} \\
\addlinespace[1.5pt]
\hspace{0.8em}\textit{Oracle} & \textit{35.397} {\footnotesize \textit{(1.107$\times$)}} & \textit{37.317} {\footnotesize \textit{(1.088$\times$)}} & \textit{36.214} {\footnotesize \textit{(1.084$\times$)}} & \textit{36.309} {\footnotesize \textit{(1.093$\times$)}} \\
\midrule
\multicolumn{5}{@{}l}{\textbf{DeepSeek-V4.1-Flash} ($\text{DP8}, \text{EP8}, W{=}256, S{=}64$)} \\
\addlinespace[2pt]
\hspace{0.8em}Static EP & 29.245 {\footnotesize (1.000$\times$)} & 29.605 {\footnotesize (1.000$\times$)} & 29.966 {\footnotesize (1.000$\times$)} & 29.605 {\footnotesize (1.000$\times$)} \\
\hspace{0.8em}Load-Time Dispersion & 28.970 {\footnotesize (1.009$\times$)} & 29.350 {\footnotesize (1.009$\times$)} & 29.938 {\footnotesize (1.001$\times$)} & 29.419 {\footnotesize (1.006$\times$)} \\
\hspace{0.8em}Load-Time Dispersion + EPLB & 27.715 {\footnotesize (1.055$\times$)} & 29.713 {\footnotesize (0.996$\times$)} & 29.966 {\footnotesize (1.000$\times$)} & 29.131 {\footnotesize (1.016$\times$)} \\
\hspace{0.8em}\textbf{\method ($K{=}0$)} & \textbf{27.591} {\footnotesize \textbf{(1.060$\times$)}} & \textbf{29.030} {\footnotesize \textbf{(1.020$\times$)}} & \textbf{29.540} {\footnotesize \textbf{(1.014$\times$)}} & \textbf{28.721} {\footnotesize \textbf{(1.031$\times$)}} \\
\hspace{0.8em}\textbf{\method (Full, $K{=}2$)} & \textbf{27.054} {\footnotesize \textbf{(1.081$\times$)}} & \textbf{28.630} {\footnotesize \textbf{(1.034$\times$)}} & \textbf{29.336} {\footnotesize \textbf{(1.021$\times$)}} & \textbf{28.340} {\footnotesize \textbf{(1.045$\times$)}} \\
\addlinespace[1.5pt]
\hspace{0.8em}\textit{Oracle} & \textit{26.873} {\footnotesize \textit{(1.088$\times$)}} & \textit{28.382} {\footnotesize \textit{(1.043$\times$)}} & \textit{28.899} {\footnotesize \textit{(1.037$\times$)}} & \textit{28.051} {\footnotesize \textit{(1.055$\times$)}} \\
\bottomrule
\end{tabular*}
\end{table*}

\begin{table*}[t]
\centering
\caption{\textbf{End-to-end high-concurrency batch-decode performance ($K{=}0$, 3-token speculative decoding).} Throughput reports full-batch decode body throughput; speedup and latency reductions relative to Static EP are shown in parentheses.}
\label{tab:e2e-decode}
\vspace{4pt}
\small
\renewcommand{\arraystretch}{1.15}
\begin{tabular*}{0.94\textwidth}{@{\extracolsep{\fill}}lrrr@{}}
\toprule
\textbf{Method} & \textbf{Throughput (tok/s)\,$\uparrow$} & \textbf{Pure TPOT (ms)\,$\downarrow$} & \textbf{Wave p90 (ms)\,$\downarrow$} \\
\midrule
\multicolumn{4}{@{}l}{\textbf{Inkling-2} ($\text{TP8}, \text{EP8}$, native MTP, $B{=}512, W{=}512, S{=}768$)} \\
\addlinespace[2pt]
\hspace{0.8em}Static EP & 22,356.5 {\footnotesize (1.000$\times$)} & 22.196 {\footnotesize (\phantom{$-$}0.00\%)} & 26,006.5 {\footnotesize (\phantom{$-$}0.00\%)} \\
\hspace{0.8em}Load-Time Dispersion & 22,438.5 {\footnotesize (1.004$\times$)} & 22.116 {\footnotesize ($-$0.36\%)} & 25,892.9 {\footnotesize ($-$0.44\%)} \\
\hspace{0.8em}\textbf{\method ($K{=}0$)} & \textbf{22,629.2} {\footnotesize \textbf{(1.012$\times$)}} & \textbf{21.933} {\footnotesize \textbf{($-$1.18\%)}} & \textbf{25,840.1} {\footnotesize \textbf{($-$0.64\%)}} \\
\midrule
\multicolumn{4}{@{}l}{\textbf{DeepSeek-V4.1-Flash} ($\text{DP8}, \text{EP8}$, DSpark, $B{=}768, W{=}512, S{=}256$)} \\
\addlinespace[2pt]
\hspace{0.8em}Static EP & 102,512.5 {\footnotesize (1.000$\times$)} & 7.153 {\footnotesize (\phantom{$-$}0.00\%)} & 8,609.9 {\footnotesize (\phantom{$-$}0.00\%)} \\
\hspace{0.8em}Load-Time Dispersion & 103,318.6 {\footnotesize (1.008$\times$)} & 7.119 {\footnotesize ($-$0.49\%)} & 8,581.9 {\footnotesize ($-$0.32\%)} \\
\hspace{0.8em}\textbf{\method ($K{=}0$)} & \textbf{104,105.9} {\footnotesize \textbf{(1.016$\times$)}} & \textbf{7.001} {\footnotesize \textbf{($-$2.13\%)}} & \textbf{8,432.5} {\footnotesize \textbf{($-$2.06\%)}} \\
\bottomrule
\end{tabular*}
\end{table*}

\subsection{Experimental Setup}
\label{sec:exp-setup}

\noindent\textbf{Baselines.} To isolate the contribution of each component in \S\ref{sec:method}, we compare each component incrementally against standard serving baselines:
\begin{itemize}[leftmargin=*, itemsep=0pt, topsep=0pt, parsep=0pt]
    \item \textbf{Static EP:} Standard expert parallelism with default static expert placement and no dynamic rebalancing. 
    \item \textbf{Load-Time Dispersion (\S\ref{sec:method-init}):} Static load-time expert dispersion applied once during model loading.
    \item \textbf{Load-Time Dispersion + EPLB~\citep{deepseekeplb}:} the representative first-order windowed-mean EPLB stacked on top of Load-Time Dispersion. 
    \item \textbf{\method ($K{=}0$, \S\ref{sec:method-init}--\S\ref{sec:method-online}):} Load-time dispersion combined with online covariance-aware dynamic swapping using zero redundant slots.
    \item \textbf{\method (Full, $K{=}2$, \S\ref{sec:method-init}--\S\ref{sec:method-split}):} Adds $K{=}2$ resident spare slots and tile-aware in-step dynamic routing on top of \method ($K{=}0$) for disaggregated prefill.    
    \item \textbf{Oracle:} A zero-skew scenario using simulated uniform routing to measure the ideal end-to-end latency lower bound.
\end{itemize}

\noindent\textbf{Models and Workloads.}
We evaluate two production-scale MoE LLMs under disaggregated prefill--decode (PD) serving: Inkling-2~\citep{redhatai_inkling_fp8_block_2026} with TP+EP and DeepSeek-V4.1-Flash-1214~\citep{deepseekai2026deepseekv41flash} with DP+EP. We construct three real-corpus long-context prefill suites (C1--C3) and high-concurrency batch-decode suites with domain shift:
\begin{itemize}[leftmargin=*, itemsep=0pt, topsep=0pt, parsep=0pt]
    \item \textbf{C1:} Uniform 64K-token books sampled from PG-19~\citep{rae2020pg19}.
    \item \textbf{C2:} 32K--128K multi-domain long-context prompts mixing LongBench-v2~\citep{bai2025longbenchv2} domains with disjoint PG-19 books.
    \item \textbf{C3:} 2K--128K mixed-length prompts with periodic domain drift, combining roughly 75\% long-context documents from LongBench-v2 and PG-19 with 25\% shorter mathematical reasoning from OpenR1-Math-220k~\citep{openr1math2025} and multi-turn chat from WildChat-1M~\citep{zhao2024wildchat} by token volume.
    \item \textbf{High-Concurrency Decode:} Six-wave batch-decode suites of 4K--8K prompts generating 1,024 output tokens per request, shifting from OpenR1-Math-220k in waves~0--2 to an eight-domain non-math mix from PG-19, WildChat-1M, and LongBench-v2 in waves~3--5. Each wave runs with 3-token speculative decoding, using native MTP on Inkling-2 at batch size $B{=}512$ and DSpark on DeepSeek-V4.1-Flash-1214 at $B \in \{256, 512, 768\}$ (H1--H3).
\end{itemize}

\noindent\textbf{Implementation.} We implement \method on top of vLLM. All experiments run on an 8$\times$NVIDIA B200 node (179~GiB per GPU) with CUDA~13.2 and PyTorch~2.14. Prefill runs with piecewise CUDA Graphs, whereas decode runs with full CUDA Graphs. Before timing each suite, we perform a warmup run. All reported results are averaged over 10 runs.

\subsection{Experimental Results}
\label{sec:exp-results}

\noindent\textbf{End-to-End Disaggregated Prefill.}
Table~\ref{tab:e2e-prefill} reports end-to-end prefill latencies and throughput speedups over Static EP across C1--C3.

\noindent\textbf{End-to-End High-Concurrency Batch Decode.}
Table~\ref{tab:e2e-decode} evaluates high-concurrency batch decode.

\section{Related Work}
\label{sec:related}
Sparse MoE layers~\citep{shazeer2017outrageously} have been widely adopted to decouple total model capacity from per-token compute in LLMs such as Mixtral~\citep{jiang2024mixtral}, DeepSeek~\citep{deepseek2024v3}, Hunyuan~\citep{tencent_hy4_2026}, Inkling~\citep{redhatai_inkling_fp8_block_2026}, Seed~\citep{bytedance2026seed2}, GLM~\citep{glm54loop26}, MiniMax~\citep{Shen2026MiniMaxM4SM}, and Qwen~\citep{yang2025qwen3}. To prevent routing collapse, earlier work uses auxiliary load-balancing losses~\citep{shazeer2017outrageously,lepikhin2021gshard,fedus2022switch}. Because these losses degrade model quality and suppress expert specialization~\citep{wang2024auxlossfree,deepseek2024v3,yang2025qwen3}, recent MoE LLMs increasingly adopt dynamic router bias updates that avoid affecting training gradients~\citep{wang2024auxlossfree,deepseek2024v3}. However, these bias updates target only long-horizon, corpus-level utilization and leave dynamic MoE load imbalance unresolved.

To accelerate MoE execution without compromising model quality, prior systems optimize distributed training~\citep{rajbhandari2022deepspeedmoe,he2022fastermoe,hwang2023tutel,zhai2023smartmoe,nie2023flexmoe,liu2023janus}, sparse MoE kernels~\citep{gale2023megablocks}, All-to-All communication~\citep{li2023lina,zhang2025comet,stephan2026incmoe,li2026onesided}, and host-to-GPU weight offloading~\citep{eliseev2023offloading,hwang2024pregated,xue2025moeinfinity,song2025promoe,fang2026fate}. For EP load balancing, EPLB~\citep{deepseekeplb} balances first-order windowed mean loads, LPLB~\citep{deepseeklplb} splits tokens across redundant replicas via linear programming, and more recent systems such as UltraEP~\citep{wei2026ultraep} and PROBE~\citep{zhu2026probe} handle per-step shifts through on-demand post-gating replication or lookahead predictive prefetching that can stall the critical path. However, none of these approaches mathematically analyzes the sources of load variance, such as co-activated experts. In contrast, \method derives an exact orthogonal decomposition of cross-GPU load variance and systematically minimizes each term through three composable components.

\section{Conclusion}
\label{sec:conclusion}
Balancing average expert loads alone leaves substantial step-to-step imbalance in MoE LLMs. \method directly minimizes total cross-GPU load variance by three composable components: load-time expert dispersion using checkpoint router weights, online covariance-aware swapping at $K{=}0$, and tile-aware in-step dynamic routing with redundant placement when $K{>}0$ spare slots per GPU are available. Across frontier MoE models and diverse workloads, \method substantially reduces load variance and improves both prefill and decode throughput.

\bibliography{reference}
\bibliographystyle{icml2027}
\end{document}